\documentclass[%
 reprint,
 amsmath,amssymb,
 aps,
 prd,
 groupedaddress,
 floatfix,
 showkeys,
]{revtex4-2}

\usepackage{graphicx}
\usepackage{booktabs}
\usepackage{hyperref}
\hypersetup{colorlinks=true,linkcolor=blue,citecolor=blue,urlcolor=blue}

\graphicspath{figures/}
\let\oldthebibliography\thebibliography
\renewcommand{\thebibliography}[1]{%
  \oldthebibliography{#1}%
  \interlinepenalty=10000\relax
}
\begin{document}

\title{Effects of Different DESI DR2 BAO Tracers on the Equation-of-State of Dark Energy}

\author{Kai-Lin Qin}
\author{Hai-Nan Lin}\email{linhn@cqu.edu.cn}
\affiliation{Department of Physics, Chongqing University, Chongqing 401331, China}

\date{\today}

\begin{abstract}
We investigate the impact of baryon acoustic oscillation (BAO) tracers from the Dark Energy Spectroscopic Instrument Data Release 2 (DESI DR2) on dark energy. We combine individual, leave-one-out, and multi-tracer BAO configurations with Type~Ia supernovae (DESY5 and Union3). To break parameter degeneracies, we also incorporate a \textit{Planck} cosmic microwave background (CMB) acoustic scale prior $\theta$ and a Big Bang Nucleosynthesis (BBN) prior, and quantify departures from the standard $\Lambda$CDM cosmology under both the $w$CDM model and the Chevallier--Polarski--Linder (CPL) parameterization. We find that departures from $w=-1$ in the $w$CDM model are primarily driven by LRG2 and $\mathrm{Ly}\alpha$, whereas the preference for dynamical dark energy ($w_a<0$) in the CPL parameterization is mainly driven by LRG3+ELG1, ELG2, and QSO. In addition, the choice of supernova sample can significantly affect the results: for any combination, DESY5 shows a greater deviation from $\Lambda$CDM than Union3. These findings reveal that the BAO tracers dominating departures from $\Lambda$CDM are model dependent, underscoring the importance of tracer selection when testing dark energy and providing key guidance for future DESI analyses.
\end{abstract}

\maketitle

\section{Introduction}\label{sec:intro}

Since its establishment, the standard cosmological model ($\Lambda\text{CDM}$) has provided a robust framework for describing the evolution of the universe, from the Big Bang to the present day ~\cite{MUKHANOV1992203,Efstathiou:2024dvn}. With only six free parameters, the $\Lambda\text{CDM}$ model has successfully accounted for various astronomical observations such as the angular power spectrum of the cosmic microwave background (CMB), the characteristic scale imprinted by baryon acoustic oscillations (BAO), and the hierarchical growth of the large-scale cosmic web~\cite{Springel_2005, Planck:2020, Cole_2005}.

However, as observational precision has continued to improve with the advent of new sky surveys, tensions have emerged between the predictions of the standard model and the latest measurements \cite{Bullock:2017xww,Perivolaropoulos:2021jda,DiValentino:2021izs}. Using the local distance ladder, Riess et al.~\cite{Riess_2019} reported a measurement of $H_0 = 74.03 \pm 1.42~\mathrm{km\,s^{-1}\,Mpc^{-1}}$, which differs from the value inferred from the Planck CMB observations under $\Lambda\text{CDM}$ at the $4.4\sigma$ significance level. This discrepancy is commonly referred to as the $H_0$ tension. Another widely discussed issue is the $S_8$ tension, namely, weak gravitational lensing and galaxy clustering measurements of the late-time Universe suggest that matter is less clustered than predicted by $\Lambda$CDM from the CMB observations \cite{Heymans_2021,Abbott_2022}. The emergence of these cosmological tensions motivates the exploration of new physics beyond the standard cosmological model \cite{Hu:2023jqc}.

To mitigate or resolve these tensions, numerous extensions to $\Lambda\text{CDM}$, including dynamical dark energy parametrizations, have been proposed~\cite{COPELAND_2006,Chevallier:2000qy,Linder_2003, Frieman_2008}. At the same time, it is essential to rigorously test these models against observational data and to quantify their statistical performance relative to $\Lambda\text{CDM}$. Building upon their earlier 2024 BAO release~\cite{Adame_2025}, the Dark Energy Spectroscopic Instrument (DESI) collaboration published their latest DR2 results and reported a preference for dynamical dark energy \cite{Abdul_Karim_2025,Abdul_Karim_2025_1}. In particular, under $\Lambda\text{CDM}$ the tension between the DESI+BBN and SH0ES $H_0$ measurements now stands at $4.5\sigma$, independent of the CMB~\cite{Abdul_Karim_2025}. While subsequent analyses indicate that BAO measurements alone do not favor $w\text{CDM}$ and question whether the evolving dark energy signal is influenced by supernova systematics~\cite{Cort_s_2024, efstathiou2025evolvingdarkenergysupernovae}, these findings provide compelling observational motivation for exploring physics beyond $\Lambda\text{CDM}$.

Recently, Chaudhary et al.~\cite{Chaudhary_2025, Chaudhary:2025vzy} examined the tracer dependence of the DESI DR2 preference for dynamical dark energy. In the first study~\cite{Chaudhary_2025}, they analyzed the DESI DR2 BAO measurements alone, both within $\Lambda$CDM and the $w_0w_a$CDM parameterization, and performed a tracer-by-tracer comparison of the inferred $\Omega_m$ and $hr_d$. They found that the apparent deviation from $\Lambda$CDM is primarily driven by the LRG1 and LRG2 tracers: removing LRG1 and/or LRG2 largely restores $\Lambda$CDM concordance ($w_0\to -1$), while the Bayes factor remains inconclusive for the full sample and provides at most weak evidence for $\Lambda$CDM when these tracers are removed. In the follow-up work \cite{Chaudhary:2025vzy}, they extended the analysis to a broader set of dark energy parameterizations, and further combined DESI DR2 with different Type Ia supernova datasets (Pantheon+, DES-Dovekie, Union3) and a compressed CMB likelihood. This extended analysis confirmed that the evidence for dynamical dark energy is still primarily driven by LRG1 and LRG2. Although most models prefer the $w_0>-1$ and $w_a<0$ quadrant, corresponding to a Quintom-B-type scenario with a phantom crossing around $z\sim 0.5$, the statistical significance remains modest, and no model shows a robust preference for dynamical dark energy using late-time datasets alone. Therefore, the DESI DR2 hint should be interpreted as a tracer-dependent and statistically modest signal rather than decisive evidence against $\Lambda$CDM.

To further extend the analysis of Chaudhary et al.~\cite{Chaudhary_2025, Chaudhary:2025vzy}, in this work we examine the constraining power of individual DESI DR2 BAO tracers and their combinations when these are combined with complementary SNe~Ia datasets, the \textit{Planck} acoustic scale prior $\theta$, and the BBN prior. This combination allows us to break the geometric degeneracies inherent in single-probe constraints~\cite{Eisenstein_2005, Betoule_2014}. Moreover, because different SNe~Ia compilations can noticeably influence the inferred dark energy constraints~\cite{Wang:2025bkk, Huang:2025som, Roy_Choudhury_2025}, we employ both DESY5 and Union3 independently to evaluate the robustness of our results. Our goal is to identify which tracers favor $\Lambda\text{CDM}$ and which prefer models beyond it. Furthermore, motivated by the finding that the LRG tracers primarily drive the evidence for evolving dark energy, we deliberately exclude LRG1 and LRG2 and exhaustively test all possible combinations of the remaining tracers, in order to test whether departures from the standard cosmological model persist in the absence of LRG data. In particular, as the $\mathrm{Ly}\alpha$ forest probes the highest redshift regime with precision advancing steadily from BOSS and eBOSS to DESI~\cite{Busca_2013, Delubac_2015, duMasdesBourboux_2020, DESI_2024_IV}, and recent studies report noticeable departures from $\Lambda\text{CDM}$ in $\mathrm{Ly}\alpha$-involved combinations~\cite{DESI_DR2_IV_2026, Capozziello_2026}, we pay specific attention to its residual impact once LRG1 and LRG2 are excluded.

The remainder of this paper is organized as follows. Section~\ref{sec:methods} describes the cosmological models, the observational datasets, and the analysis methods used in this work. Section~\ref{sec:results} presents the results of our analysis and discusses their implications. Finally, Section~\ref{sec:conclusions} summarizes our main conclusions.

\section{Model and Methods}\label{sec:methods}

\subsection{Cosmological Models}

Under the assumption of the cosmological principle, the large-scale spacetime geometry of the universe is described by the Friedmann-Lema\^{\i}tre-Robertson-Walker (FLRW) metric. For a spatially flat universe ($k = 0$), in comoving spherical coordinates $(t, r, \theta, \phi)$, the line element is given by
\begin{equation}
ds^2 = dt^2 - a^2(t)\left[ dr^2 + r^2(d\theta^2 + \sin^2\theta d\phi^2) \right],
\label{eq:flrw_metric}
\end{equation}
where $t$ denotes cosmic time, and $a(t) = (1+z)^{-1}$ is the dimensionless cosmic scale factor normalized to unity today ($a_0 = 1$). The Hubble parameter $H(t) \equiv \dot{a}(t)/a(t)$ characterizes the cosmic expansion rate.

To investigate whether dark energy evolves dynamically while avoiding the unphysical divergence of linear redshift expansions ($w(z) = w_0 + w_1 z$) at high redshifts, Chevallier \& Polarski \cite{Chevallier:2000qy} and Linder \cite{Linder_2003} proposed an expansion of the dark energy equation of state $w \equiv p/\rho$ in terms of the scale factor $a$, known as the CPL parametrization~\cite{Frieman_2008},
\begin{equation}
w(a) = w_0 + w_a (1 - a) = w_0 + w_a \frac{z}{1+z},
\label{eq:cpl_eos}
\end{equation}
where $w_0$ represents the present value of the equation of state, and $w_a \equiv -dw/da$ characterizes its dynamical evolution rate.

In a spatially flat universe containing pressure-less matter ($\Omega_m$) and dark energy ($\Omega_{\mathrm{DE}} = 1 - \Omega_m$), combining the Friedmann and continuity equations with Eq.~\eqref{eq:cpl_eos} yields the Hubble expansion rate under the CPL parametrization:
\begin{equation}
\begin{split}
H(z) = H_0 \Big[ &\Omega_m (1+z)^3 + (1-\Omega_m) (1+z)^{3(1+w_0+w_a)} \\
&\times \exp\left( -3w_a \frac{z}{1+z} \right) \Big]^{1/2},
\end{split}
\label{eq:hz_cpl}
\end{equation}
where $H_0$ is the present Hubble constant, and $\Omega_i \equiv \rho_{i,0}/\rho_{\mathrm{crit},0}$ is the normalized energy density of the $i$-th component, with $\rho_{\mathrm{crit},0} \equiv 3H_0^2/(8\pi G)$ the critical energy density today. Setting $w_a = 0$ reduces the equation of state to a constant, $w(z) = w$, which recovers the $w$CDM model with
\begin{equation}
H(z) = H_0 \big[\Omega_m (1+z)^3 + (1-\Omega_m) (1+z)^{3(1+w)} \big]^{1/2}.
\label{eq:hz_wcdm}
\end{equation}
Further fixing $w_0 = -1$ restores a constant vacuum energy density, recovering the baseline $\Lambda$CDM model,
\begin{equation}
H(z) = H_0 \left[\Omega_m (1+z)^3 + (1-\Omega_m) \right]^{1/2}.
\label{eq:hz_lcdm}
\end{equation}

\subsection{Observational Datasets and Analysis Methods}

Our analysis is based on observational data gathered from BAO measurements, Type~Ia supernovae, and early-universe priors, as detailed below.

\begin{itemize}
  \item \textbf{DESI DR2 BAO:} We employ the latest BAO measurements from the second data release of the Dark Energy Spectroscopic Instrument (DESI DR2)~\cite{Abdul_Karim_2025}. The data comprise seven distinct cosmological tracers spanning $0.1 < z < 4.2$: the Bright Galaxy Survey (BGS, $z_{\mathrm{eff}} \approx 0.295$), three Luminous Red Galaxy bins (LRG1 at $z_{\mathrm{eff}} \approx 0.510$, LRG2 at $z_{\mathrm{eff}} \approx 0.706$, and the joint LRG3+ELG1 sample at $z_{\mathrm{eff}} \approx 0.934$), Emission Line Galaxies (ELG2 at $z_{\mathrm{eff}} \approx 1.321$), Quasars (QSO at $z_{\mathrm{eff}} \approx 1.484$), and the Lyman-$\alpha$ forest ($\mathrm{Ly}\alpha$, $z_{\mathrm{eff}} \approx 2.330$).

  \item \textbf{Type~Ia Supernovae (SNe~Ia):} To break geometric degeneracies with complementary standard candles, we employ two state-of-the-art SNe~Ia compilations:
  \begin{enumerate}
    \item \textit{DESY5}~\cite{Abbott_2024}: The 5-year supernova sample from the Dark Energy Survey, consisting of {1635} photometrically classified high-redshift SNe~Ia ($0.1 < z < 1.13$) combined with 194 low-redshift SNe ($z < 0.1$).
    \item \textit{Union3}~\cite{Rubin_2025}: The comprehensive compilation analyzed within the UNITY Bayesian framework, containing 2087 SNe~Ia spanning $0.010 < z < 2.26$.
  \end{enumerate}

  \item \textbf{CMB Sound Horizon Angular Scale ($\theta$):} We adopt a Gaussian prior on the angular scale of the acoustic sound horizon ($\theta_{\mathrm{MC}}$) from the \textit{Planck} 2018 final release~\cite{Planck:2020}, providing a precise geometric anchor for the early-universe acoustic scale.

  \item \textbf{Big Bang Nucleosynthesis (BBN):} To determine the physical baryon density $\Omega_b h^2$, we incorporate a prior from Big Bang Nucleosynthesis (BBN) based on primordial deuterium abundance measurements~\cite{Cooke_2018}.
\end{itemize}

Following the methodology of the Planck Collaboration \cite{Planck:2020}, we adopt uninformative flat priors on the dark energy equation of state ($w$ or $w_0 \in [-3, 1]$, and $w_a \in [-5, 5]$), alongside wide flat priors on $\Omega_c h^2 \in [0.001, 0.99]$, {$H_0 \in [20, 100]~\mathrm{km\,s^{-1}\,Mpc^{-1}}$,} $n_s \in [0.8, 1.2]$, and $\ln(10^{10}A_s) \in [1.61, 3.91]$. Informative Gaussian priors are restricted to external geometric and physical anchors: the BBN prior $\Omega_b h^2 = 0.02218 \pm 0.00055$~\cite{Cooke_2018}, the \textit{Planck} 2018 compressed acoustic scale $100\theta_s = 1.04090 \pm 0.00031$~\cite{Planck:2020}, while fixing $\sum m_\nu = 0.06~\mathrm{eV}$.

Cosmological parameter inference and posterior distributions are sampled using the Markov Chain Monte Carlo (MCMC) framework implemented in the publicly available python code \texttt{Cobaya}~\cite{Torrado_2021}. The convergence of the MCMC chains is monitored using the Gelman-Rubin diagnostic~\cite{Vehtari_2021}. The resulting Markov chains and posterior distributions are analyzed and visualized using a combination of \texttt{GetDist}~\cite{Lewis:2019xzd} and \texttt{matplotlib}~\cite{Hunter_2007}.

To quantify the deviation of the resulting constraints from the standard cosmological model, we adopt a simple tool by slightly modifying an empirical formula. In cosmological analyses, this empirical formula is often used to evaluate tensions between two measurements~\cite{Di_Valentino_2025, Raveri_2019}:
\begin{equation}
D_{\mathrm{quad}} = \frac{\left|\mu_{\mathrm{A}} - \mu_{\mathrm{B}}\right|}{\sqrt{\sigma_{\mathrm{A}}^2 + \sigma_{\mathrm{B}}^2}},
\label{eq:dquad}
\end{equation}
where $\mu$ and $\sigma$ denote the mean value and variance of the parameter from datasets $\mathrm{A}$ and $\mathrm{B}$. Adapting this expression to measure departures from the baseline $\Lambda\text{CDM}$ model ($w$ or $w_0 = -1$ and $w_a = 0$), we obtain two simple metrics:
\begin{equation}
S_w = \frac{w + 1}{\sigma_{w}}, \qquad S_{w_a} = \frac{w_a}{\sigma_{w_a}}.
\label{eq:sw}
\end{equation}

\section{Results}\label{sec:results}

In this section, we evaluate constraints on both the $w$CDM model and the CPL parametrization using individual DESI DR2 BAO tracers as well as their multi-tracer combinations. We begin by analyzing individual tracers combined with complementary Type~Ia supernovae (DESY5 or Union3), the acoustic scale prior $\theta$, and the BBN prior. This strategy contrasts with that of Chaudhary et al.~\cite{Chaudhary_2025, Chaudhary:2025vzy}, who analyzed single tracers in isolation. While isolating BAO tracers helps isolate dataset-level dynamical signals, single-tracer BAO measurements alone suffer from substantial geometric degeneracies and lack robust constraining power. By complementing individual and combined tracers with external standard candles and early-universe geometric anchors, we can robustly break parameter degeneracies and quantify departures from $\Lambda\text{CDM}$ using the statistical metrics $S_w$ and $S_{w_a}$.

\subsection{Individual Tracer Constraints}\label{subsec:single}

\begin{figure*}[htbp]
  \includegraphics[width=0.76\textwidth]{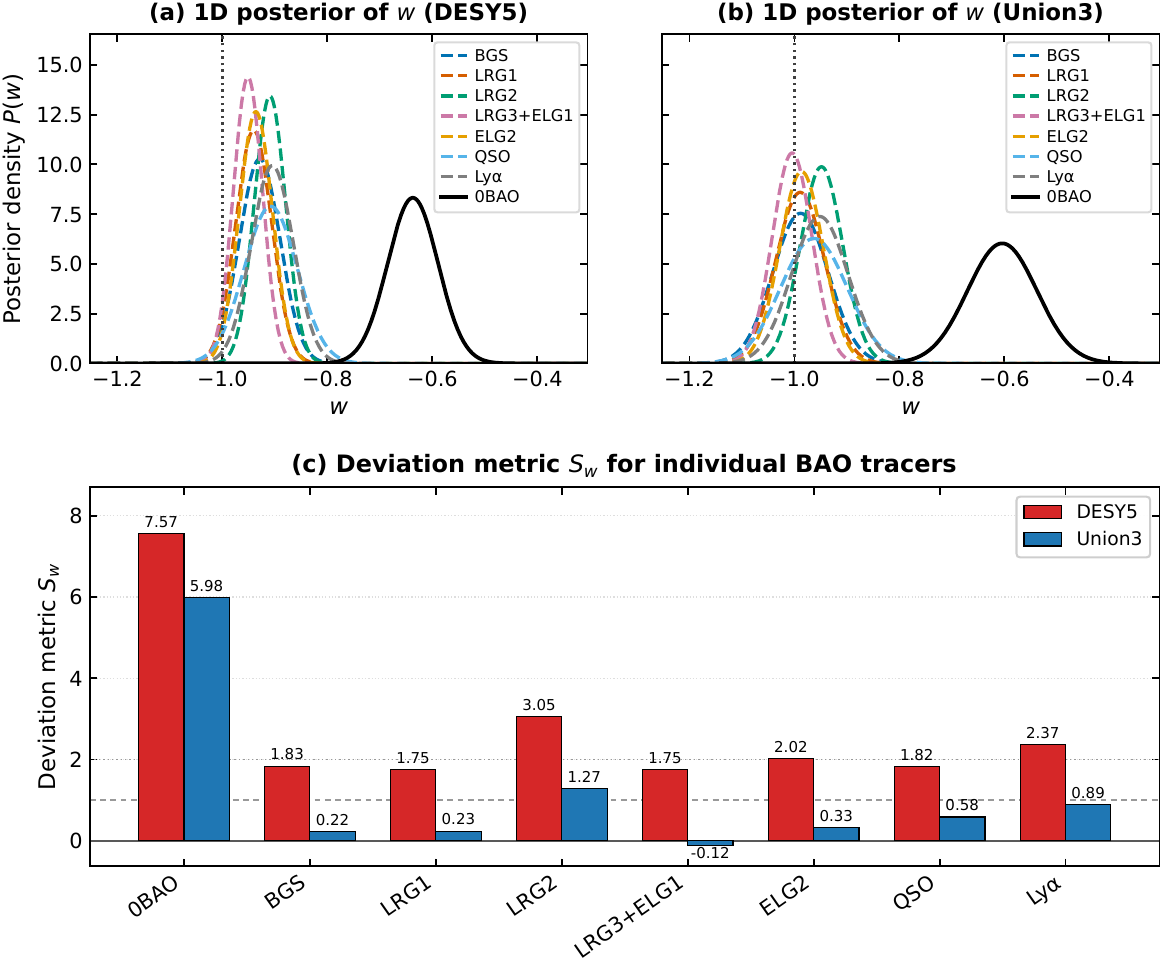}
  \caption{\label{fig:wcdm_single}Cosmological constraints on the $w\text{CDM}$ model from individual BAO tracer combined with DESY5 or Union3 supernovae sample. (a) 1D posteriors of $w$ with DESY5 supernovae; (b) 1D posteriors of $w$ with Union3 supernovae; (c) the deviation metric $S_w$.}
\end{figure*}

The top panel of Figure~\ref{fig:wcdm_single} displays the one-dimensional marginalized posterior distributions of the dark energy equation-of-state parameter $w$ under the $w\text{CDM}$ model for individual DESI DR2 BAO tracers combined with DESY5 or Union3. Evidently, the 0BAO baseline (the case without any BAO data point) exhibits the largest departure from the standard $\Lambda\text{CDM}$ model, yielding $w = -0.637 \pm 0.048$ for DESY5 and $w = -0.604 \pm 0.066$ for Union3 (see Table~\ref{tab:single_constraints}), which deviate from $\Lambda$CDM at $7.57\sigma$ and $5.98\sigma$, respectively. This behavior arises because supernova datasets combined with early geometric priors still retain a residual degeneracy in the $w\text{CDM}$ model; incorporating BAO standard rulers efficiently breaks this degeneracy, shifting $w$ back toward the cosmological constant value ($w\to -1$)~\cite{efstathiou2025evolvingdarkenergysupernovae,Cort_s_2024,Betoule_2014,Eisenstein_2005}. To quantitatively standardize these departures and assess the constraining power of each individual tracer, we evaluate the deviation metric $S_w$ in the bottom panel of Figure~\ref{fig:wcdm_single}. Although different supernova compilations can alter the quantitative degree of deviation~\cite{Wang:2025bkk,Huang:2025som,Roy_Choudhury_2025}, they do not affect the qualitative tendencies of individual tracers. Figure~\ref{fig:wcdm_single} shows that, within the $w\text{CDM}$ framework, combining BAO with supernova datasets indicates that LRG2 exhibits the most significant departure from the standard cosmological model ($S_w = 3.05$ for DESY5 and $1.27$ for Union3). Similar conclusions were reported in Ref.~\cite{Adame_2025} based on the DESI DR1 dataset.

\begin{table*}[htbp]
  \caption{\label{tab:single_constraints}Cosmological constraints on $w$CDM and CPL models from individual BAO tracer combined with DESY5 or Union3 supernovae sample. ``0BAO" denotes the case without any BAO data point.}
  \begin{ruledtabular}
  \begin{tabular}{lcccccc}
    & \multicolumn{2}{c}{$w$CDM} & \multicolumn{4}{c}{CPL} \\
    \cmidrule(lr){2-3}\cmidrule(lr){4-7}
    & DESY5 & Union3 & \multicolumn{2}{c}{DESY5} & \multicolumn{2}{c}{Union3} \\
    \cmidrule(lr){4-5}\cmidrule(lr){6-7}
    tracer & $w$ & $w$ & $w_0$ & $w_a$ & $w_0$ & $w_a$ \\
    \colrule
    0BAO      & $-0.637 \pm 0.048$ & $-0.604 \pm 0.066$ & $-0.627 \pm 0.057$ & $-0.229 \pm 0.425$ & $-0.580 \pm 0.086$ & $-0.422 \pm 0.461$ \\
    BGS       & $-0.929 \pm 0.039$ & $-0.988 \pm 0.053$ & $-0.734 \pm 0.097$ & $-1.438 \pm 0.666$ & $-0.775 \pm 0.128$ & $-1.397 \pm 0.778$ \\
    LRG1      & $-0.940 \pm 0.034$ & $-0.989 \pm 0.046$ & $-0.752 \pm 0.094$ & $-1.271 \pm 0.591$ & $-0.786 \pm 0.133$ & $-1.211 \pm 0.739$ \\
    LRG2      & $-0.910 \pm 0.030$ & $-0.949 \pm 0.040$ & $-0.743 \pm 0.087$ & $-1.022 \pm 0.499$ & $-0.763 \pm 0.118$ & $-1.001 \pm 0.611$ \\
    LRG3+ELG1 & $-0.951 \pm 0.028$ & $-1.004 \pm 0.038$ & $-0.715 \pm 0.084$ & $-1.302 \pm 0.438$ & $-0.742 \pm 0.114$ & $-1.267 \pm 0.526$ \\
    ELG2      & $-0.936 \pm 0.032$ & $-0.986 \pm 0.041$ & $-0.688 \pm 0.085$ & $-1.282 \pm 0.432$ & $-0.696 \pm 0.123$ & $-1.327 \pm 0.550$ \\
    QSO       & $-0.908 \pm 0.051$ & $-0.963 \pm 0.064$ & $-0.666 \pm 0.094$ & $-1.378 \pm 0.487$ & $-0.648 \pm 0.137$ & $-1.557 \pm 0.656$ \\
    Ly$\alpha$& $-0.905 \pm 0.040$ & $-0.952 \pm 0.054$ & $-0.711 \pm 0.085$ & $-1.042 \pm 0.461$ & $-0.719 \pm 0.127$ & $-1.145 \pm 0.628$ \\
  \end{tabular}
  \end{ruledtabular}
\end{table*}

\begin{figure*}[htbp]
  \includegraphics[width=0.76\textwidth]{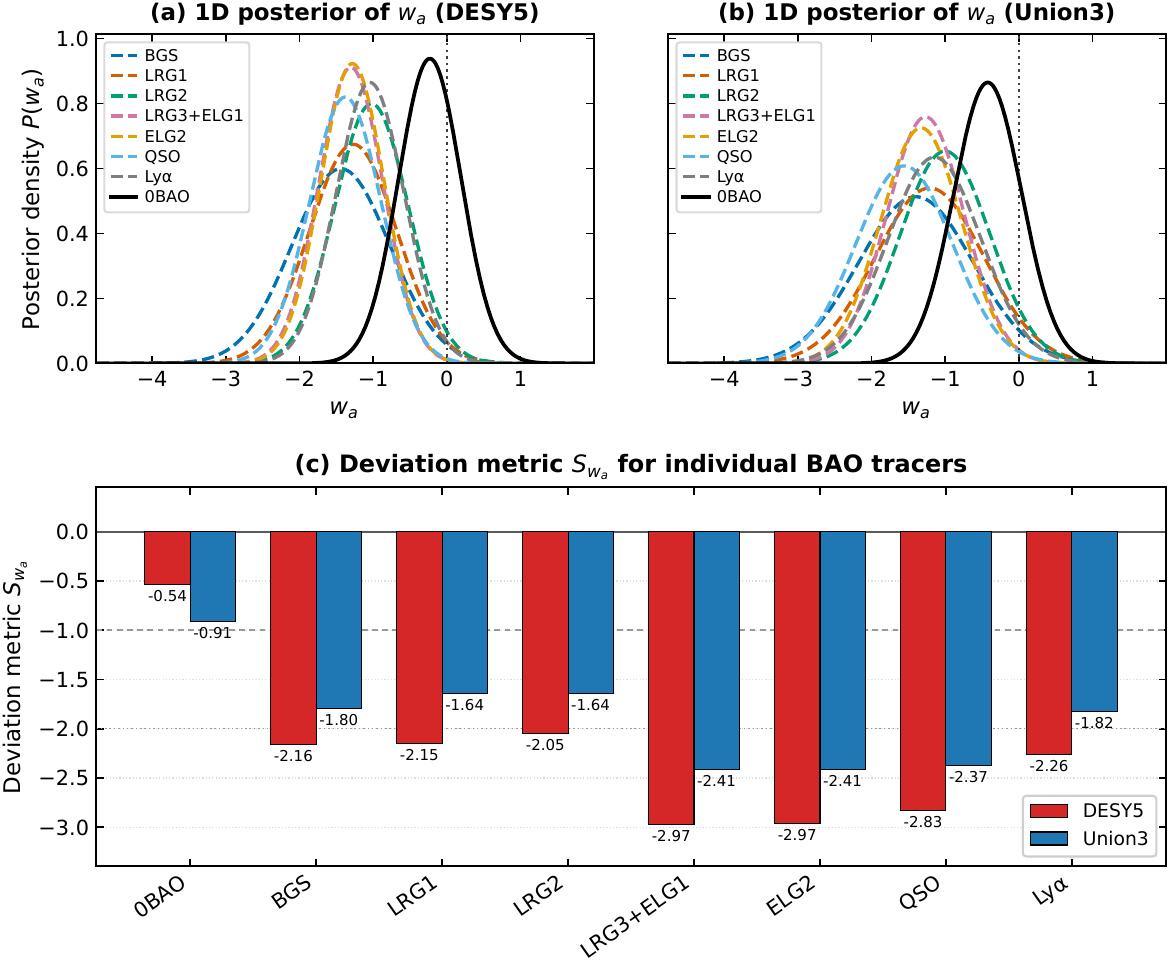}
  \caption{\label{fig:cpl_single}Cosmological constraints on the CPL model from individual BAO tracer combined with DESY5 or Union3 supernovae sample. (a) 1D posteriors of $w_a$ with DESY5 supernovae; (b) 1D posteriors of $w_a$ with Union3 supernovae; (c) the deviation metric $S_{w_a}$.}
\end{figure*}

Under the dynamical CPL parametrization, however, the situation changes noticeably. While Chaudhary et al.~\cite{Chaudhary_2025, Chaudhary:2025vzy} found that LRG2 remains the dominant driver of dynamical dark energy when analyzed in isolation, combining the tracers with complementary external datasets reveals a different hierarchy, as demonstrated in Table~\ref{tab:single_constraints} and Figure~\ref{fig:cpl_single}. Unlike in the $w\text{CDM}$ case, the 0BAO baseline under CPL does not favor dynamical dark energy, yielding $w_a$ consistent with zero ($w_a = -0.229 \pm 0.425$ for DESY5 and $-0.422 \pm 0.461$ for Union3). Instead, the strongest dynamical dark energy signals are driven by LRG3+ELG1 and ELG2 traces (both with $S_{w_a} = -2.97$ for DESY5 and $S_{w_a} = -2.41$ for Union3), immediately followed by the QSO tracer (with $S_{w_a} = -2.83$ and $-2.37$ for DESY5 and Union3, respectively), as is clearly seen from the $S_{w_a}$ metric shown in the lower panel of Figure~\ref{fig:cpl_single}.

A similar phenomenon was noted in Ref.~\cite{Adame_2025}: in their analysis of DESI DR1 data alone, the equation of state at $z \lesssim 0.5$ prefers higher values, preferentially pulling $w_0$ to values less negative than $-1$. To accommodate the remaining DESI measurements that align well with $\Lambda\text{CDM}$ predictions, the parameter $w_a$ is driven to strongly negative values in order to compensate the integrated effect of $w(z)$ for those observables at higher redshift. A similar situation is observed in Table~\ref{tab:single_constraints}. Although the less negative $w_0$ originates from the low-redshift supernova compilations and geometric priors in the 0BAO baseline ($w_0 = -0.637 \pm 0.048$ for DESY5 and $-0.604 \pm 0.066$ for Union3) rather than an individual BAO bin, the physical consequence remains identical. When individual BAO tracers at higher redshifts are introduced, their consistency with $\Lambda\text{CDM}$ geometry requires $w_a$ to take strongly negative values ($w_a \sim -1.0\text{ to }-1.5$) to compensate the cumulative integrated effect of the elevated low-redshift equation of state.

In summary, when combined with Type~Ia supernovae, LRG2 has a less pronounced influence on dynamical dark energy than anticipated, whereas the LRG3+ELG1, ELG2 and QSO tracers have a more substantial impact (see Figure~\ref{fig:cpl_single}). For a given tracer, the preference for dynamical dark energy is stronger when combined with DESY5 than with Union3. As demonstrated in Table~\ref{tab:single_constraints}, tracers involving ELG provide the tightest constraints on $w_a$, with LRG3+ELG1 yielding the lowest uncertainty ($\sigma_{w_a} = 0.526$) when combined with Union3, and ELG2 yielding the lowest uncertainty ($\sigma_{w_a} = 0.432$) when combined with DESY5.

\subsection{Leave-One-Out Tracer Constraints}\label{subsec:loo}

\begin{figure*}[htbp]
  \includegraphics[width=0.76\textwidth]{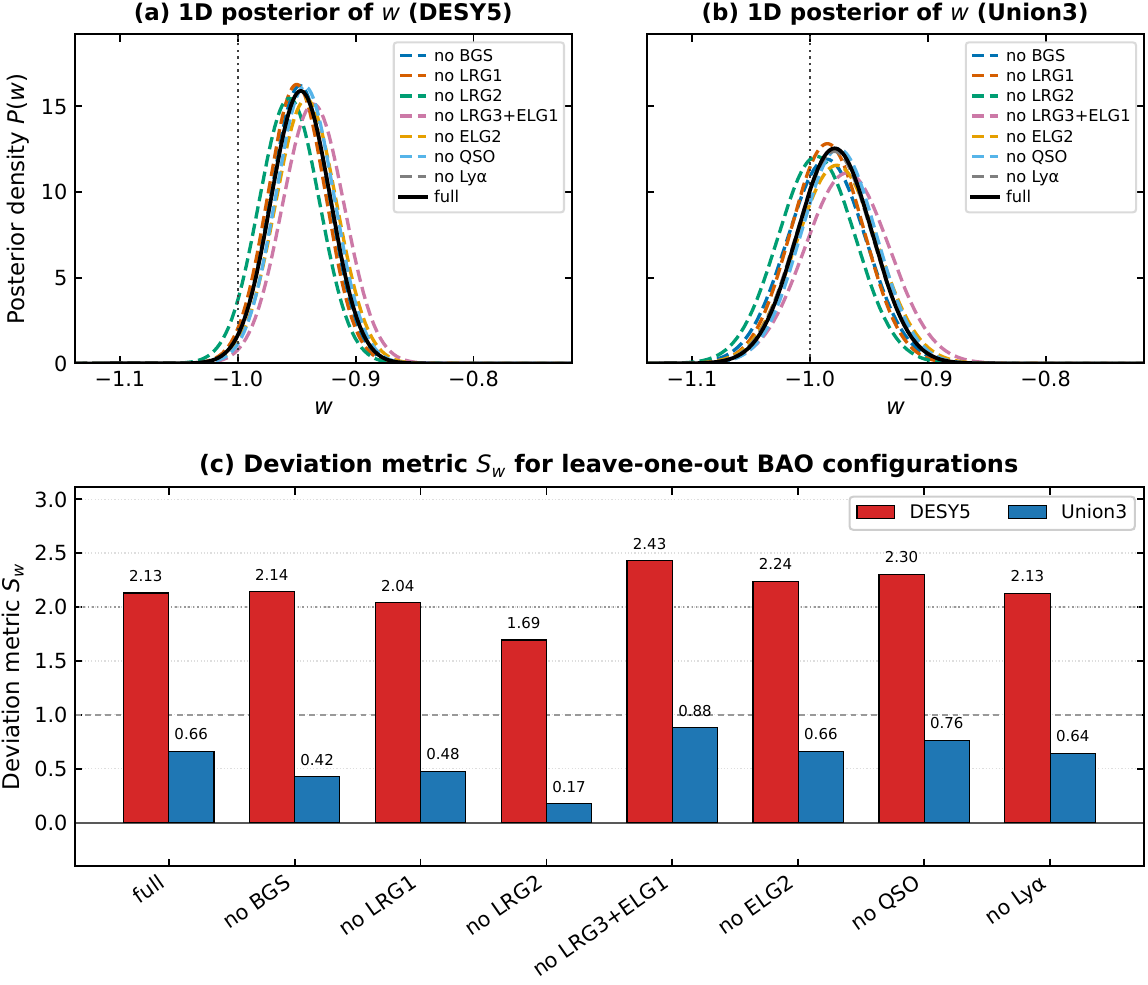}
  \caption{\label{fig:wcdm_loo}Cosmological constraints on the $w\text{CDM}$ model from the full and leave-one-out BAO tracer combined with DESY5 and Union3 supernovae. (a) 1D posteriors of $w$ with DESY5 supernovae; (b) 1D posteriors of $w$ with Union3 supernovae; (c) the deviation metric $S_w$.}
\end{figure*}

To assess the sensitivity and internal consistency of the joint BAO dataset, we perform a leave-one-out analysis by omitting each tracer in turn from the full seven-tracer sample, and the results are summarized in Table~\ref{tab:loo_constraints} and Figure \ref{fig:wcdm_loo}. When all seven BAO tracers are included simultaneously (the ``full'' baseline), the joint constraints on the $w\text{CDM}$ model are $w = -0.947 \pm 0.025$ for DESY5 ($S_w = 2.13$) and $w = -0.979 \pm 0.032$ for Union3 ($S_w = 0.66$).

\begin{table*}[htbp]
  \caption{\label{tab:loo_constraints}Cosmological constraints on $w$CDM and CPL models from the full joint BAO likelihood and the leave-one-out tracer analysis (dropping one tracer at a time), combined with the DESY5 or Union3 supernova sample.}
  \begin{ruledtabular}
  \begin{tabular}{lcccccc}
    & \multicolumn{2}{c}{$w$CDM} & \multicolumn{4}{c}{CPL} \\
    \cmidrule(lr){2-3}\cmidrule(lr){4-7}
    & DESY5 & Union3 & \multicolumn{2}{c}{DESY5} & \multicolumn{2}{c}{Union3} \\
    \cmidrule(lr){4-5}\cmidrule(lr){6-7}
    tracer & $w$ & $w$ & $w_0$ & $w_a$ & $w_0$ & $w_a$ \\
    \colrule
    full         & $-0.947 \pm 0.025$ & $-0.979 \pm 0.032$ & $-0.830 \pm 0.062$ & $-0.585 \pm 0.284$ & $-0.870 \pm 0.087$ & $-0.460 \pm 0.342$ \\
    no BGS       & $-0.947 \pm 0.025$ & $-0.986 \pm 0.033$ & $-0.815 \pm 0.064$ & $-0.679 \pm 0.304$ & $-0.864 \pm 0.089$ & $-0.530 \pm 0.357$ \\
    no LRG1      & $-0.950 \pm 0.025$ & $-0.985 \pm 0.031$ & $-0.808 \pm 0.065$ & $-0.717 \pm 0.305$ & $-0.856 \pm 0.090$ & $-0.564 \pm 0.361$ \\
    no LRG2      & $-0.956 \pm 0.026$ & $-0.994 \pm 0.033$ & $-0.833 \pm 0.064$ & $-0.627 \pm 0.303$ & $-0.894 \pm 0.089$ & $-0.429 \pm 0.360$ \\
    no LRG3+ELG1 & $-0.936 \pm 0.026$ & $-0.968 \pm 0.036$ & $-0.837 \pm 0.063$ & $-0.520 \pm 0.308$ & $-0.880 \pm 0.089$ & $-0.395 \pm 0.360$ \\
    no ELG2      & $-0.942 \pm 0.026$ & $-0.977 \pm 0.035$ & $-0.831 \pm 0.064$ & $-0.591 \pm 0.310$ & $-0.872 \pm 0.090$ & $-0.464 \pm 0.372$ \\
    no QSO       & $-0.943 \pm 0.025$ & $-0.976 \pm 0.032$ & $-0.830 \pm 0.062$ & $-0.577 \pm 0.295$ & $-0.877 \pm 0.086$ & $-0.426 \pm 0.342$ \\
    no Ly$\alpha$& $-0.947 \pm 0.025$ & $-0.979 \pm 0.032$ & $-0.816 \pm 0.063$ & $-0.659 \pm 0.301$ & $-0.858 \pm 0.090$ & $-0.534 \pm 0.369$ \\
  \end{tabular}
  \end{ruledtabular}
\end{table*}

Under the $w\text{CDM}$ model, omitting most individual tracers leaves both the marginalized posterior distribution of $w$ and the deviation metric $S_w$ virtually unchanged relative to the full baseline ($S_w \approx 2.0-2.4$ for DESY5 and $S_w \approx 0.4-0.9$ for Union3), as illustrated in Figure~\ref{fig:wcdm_loo}. The prominent exception is LRG2: in the top panel of Figure~\ref{fig:wcdm_loo}, the posterior curve for ``no LRG2'' visibly shifts leftward toward the $\Lambda\text{CDM}$ prediction ($w = -1$), causing $S_w$ in the bottom panel to drop noticeably from 2.13 to $1.69$ for DESY5, and from 0.66 to $0.17$ for Union3. This systematic response demonstrates that LRG2 serves as the primary individual tracer pulling the constant equation of state away from $\Lambda\text{CDM}$, consistent with the results found in Chaudhary et al.~\cite{Chaudhary_2025, Chaudhary:2025vzy}.

\begin{figure*}[htbp]
  \includegraphics[width=0.76\textwidth]{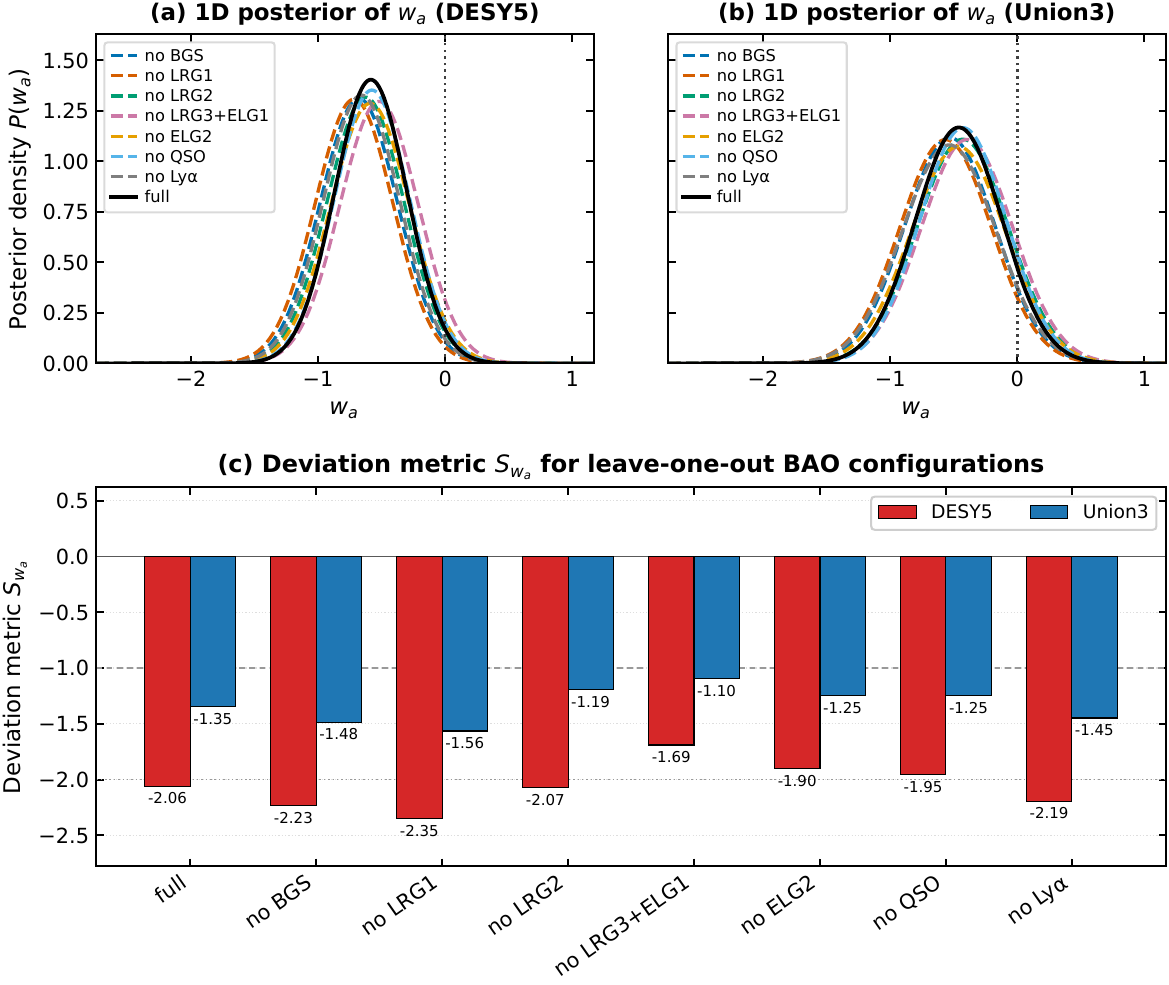}
  \caption{\label{fig:cpl_loo}Cosmological constraints on the CPL parametrization from the full and leave-one-out BAO tracer combined with DESY5 and Union3 supernovae. (a) 1D posteriors of $w_a$ with DESY5 supernovae; (b) 1D posteriors of $w_a$ with Union3 supernovae; (c) the deviation metric $S_{w_a}$.}
\end{figure*}

Under the CPL parametrization, the leave-one-out constraints reveal remarkable resilience. As shown in Figure~\ref{fig:cpl_loo} and Table~\ref{tab:loo_constraints}, the one-dimensional posterior distributions of $w_a$ remain tightly clustered around the ``full" baseline across all leave-one-out subsets, yielding $w_a$ hovering steadily within $[-0.72, -0.40]$ across both supernova compilations. Omitting LRG3+ELG1 tracer moderately softens the dynamical departure, shifting $S_{w_a}$ from $-2.06$ to $-1.69$ for DESY5 and from $-1.35$ to $-1.10$ for Union3. Nevertheless, a consistent preference for dynamical dark energy ($S_{w_a} \lesssim -1.1$ for Union3 combination, and $S_{w_a} \lesssim -1.69$ for DESY5 combination) persists across every leave-one-out subset. This indicates that the dynamical dark energy evidence under CPL parameterization is distributed across multiple complementary tracers rather than being an artifact of any single measurement.

Overall, the leave-one-out results in this subsection are fully consistent with the conclusions of Section~\ref{subsec:single}. Under the $w\text{CDM}$ model, removing LRG2 leads to the most significant drop in the departure from $\Lambda\text{CDM}$, whereas under the CPL parametrization, omitting LRG3+ELG1 produces the strongest attenuation.

\subsection{Tracer Combinations and Robustness Analysis}

\begin{figure*}[htbp]
  \includegraphics[width=1.0\textwidth]{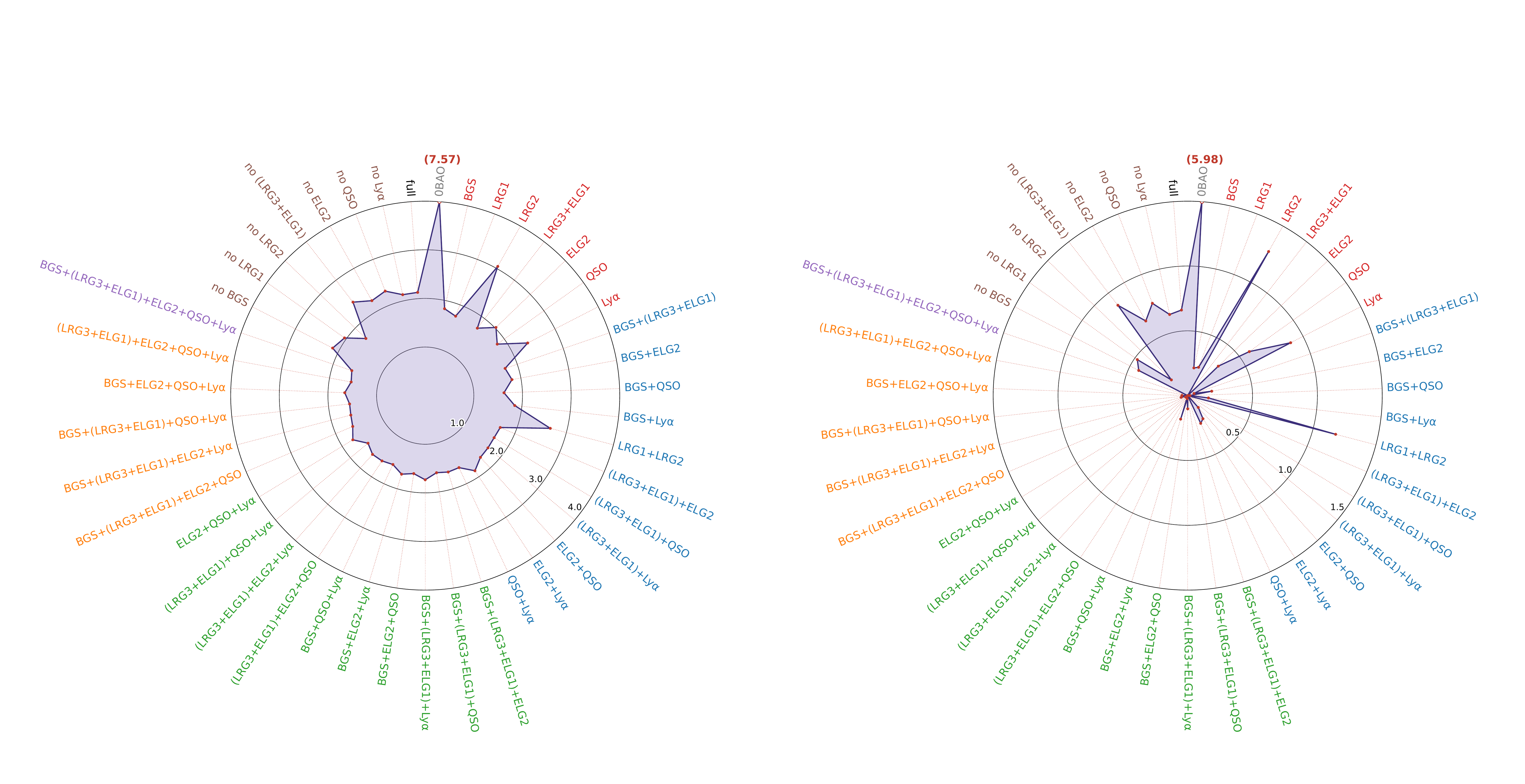}
  \caption{\label{fig:wcdm_Sw_radar}Radar charts of the deviation metric $S_w$ across all BAO tracer combinations under the $w\text{CDM}$ model, combined with DESY5 (left) and Union3 (right). The radial axes extend up to $S_w = 4.0$ in the left panel and $S_w = 1.5$ in the right panel; the out-of-range 0BAO baselines are clipped at the outer boundary, with their unclipped values shown in parentheses. Spoke labels are ordered clockwise and color-coded by tracer multiplicity: light gray indicates the dataset excluding BAO (0BAO); red, blue, green, orange, and purple represent combinations of one to five tracers, respectively; gray denotes the six-tracer leave-one-out subsets (from no~BGS to no~Ly$\alpha$); bold black denotes the full BAO dataset (full). Note that LRG3+ELG1 is a single combined tracer and is enclosed in parentheses as (LRG3+ELG1) in composite and leave-one-out labels to distinguish it from separate tracers.}
\end{figure*}

In the previous two subsections, we showed that LRG1 and LRG2 indeed have a substantial influence on the $w\text{CDM}$ model. We now investigate whether combinations of the remaining tracers can still reveal any departures from the standard cosmological model. We present our comprehensive results in the radar charts of Figure~\ref{fig:wcdm_Sw_radar}, which encompass the baseline without BAO (0BAO), individual tracers, multi-tracer combinations, leave-one-out configurations, and the full BAO dataset. Specifically, we systematically tested all possible combinations of the remaining tracers after excluding both LRG1 and LRG2. 

Among the tested tracer configurations in Figure~\ref{fig:wcdm_Sw_radar}, the 0BAO baseline shows the largest deviation from $\Lambda$CDM, followed by the individual LRG2 and Ly$\alpha$ tracers. In the leave-one-out configuration, omitting LRG2 produces the largest drop in $S_w$. This relative ordering is insensitive to the choice of SNe~Ia compilation. However, a systematic offset appears between the two supernova datasets: once LRG1, LRG2, and Ly$\alpha$ are excluded, the remaining combinations with Union3 align with $\Lambda$CDM ($S_w \lesssim 0.5$), whereas those with DESY5 retain a mild offset of $S_w \approx 1.5\text{--}1.7$. Thus, the residual tension in the DESY5 joint constraints originates mainly from the DESY5 compilation itself rather than the remaining BAO tracers. Consequently, under the $w\text{CDM}$ model, BAO-induced departures from $\Lambda$CDM become negligible across the subsets only after LRG1, LRG2, and Ly$\alpha$ are excluded.

Once LRG1 and LRG2 are excluded, incorporating the $\mathrm{Ly}\alpha$ tracer can, in certain subsets, increase the departure from the standard cosmological model; for example, when combined with DESY5, adding $\mathrm{Ly}\alpha$ to ELG2+QSO raises $S_w$ from $1.703$ to $1.743$. However, adding $\mathrm{Ly}\alpha$ does not universally increase $S_w$; for instance, in the case of BGS+QSO, the inclusion of $\mathrm{Ly}\alpha$ lowers $S_w$ from $1.621$ to $1.564$. Although these shifts are relatively subtle, the subsets exhibiting the largest remaining deviations among all combinations without LRG1 and LRG2 almost invariably involve the $\mathrm{Ly}\alpha$ tracer, such as BGS+$\mathrm{Ly}\alpha$ ($S_w = 1.851$) and ELG2+$\mathrm{Ly}\alpha$ ($S_w = 1.853$). Because the $\mathrm{Ly}\alpha$ forest probes the highest redshift regime ($z_{\mathrm{eff}} \approx 2.33$), it has previously attracted substantial attention, with certain data combinations yielding deviations up to $3.1\sigma$ from $\Lambda\text{CDM}$~\cite{Delubac_2015, DESI_DR2_IV_2026, Capozziello_2026}. Moreover, observational and pipeline techniques for $\mathrm{Ly}\alpha$ have evolved rapidly~\cite{Busca_2013, Delubac_2015, duMasdesBourboux_2020, DESI_2024_IV}, enabling DESI to achieve sub-percent precision ($0.65\%$ on the isotropic scale) and to incorporate a systematic error term for the nonlinear BAO shift for the first time~\cite{Abdul_Karim_2025_1}. Nonetheless, under the observational configurations and model choices adopted in this work, the impact of $\mathrm{Ly}\alpha$ in driving dynamical dark energy is not as prominent as previously anticipated.

\section{Conclusions}\label{sec:conclusions}

In this work, we investigated cosmological constraints by combining individual and grouped DESI DR2 BAO tracers with Type~Ia supernovae (DESY5 and Union3) alongside BBN and CMB acoustic scale priors under both the $w\text{CDM}$ and CPL frameworks. Under the $w\text{CDM}$ model, the supernova datasets by themselves exhibit notable departures from $w = -1$, and the inclusion of BAO tracers systematically mitigates this departure. When combined with supernovae, the remaining departures from $w = -1$ are predominantly driven by LRG2 and $\mathrm{Ly}\alpha$, with DESY5 consistently yielding larger deviations than Union3. Under the CPL parametrization, all individual tracers exhibit a preference for dynamical dark energy, with the strongest preference provided by LRG3+ELG1, ELG2, and QSO.

Supernovae have a considerable impact on the results: in every combination considered, the DESY5 supernova sample deviates more strongly from $\Lambda\text{CDM}$ than the Union sample. Different tracers also exhibit distinct behavior across models. In particular, LRG3+ELG1, ELG2, and QSO are closely consistent with $\Lambda\text{CDM}$ in the $w\text{CDM}$ model but shift to favor dynamical dark energy under the CPL parametrization. This behavior is largely attributable to an integrated compensatory effect between low-redshift supernovae and intermediate- to high-redshift BAO measurements.

Our results may suggest that the standard $w_0w_a$ parametrization oversimplifies the genuine evolutionary process of dark energy. In addition, potential tensions among disparate observational datasets can influence model conclusions. Consequently, it remains challenging to confirm whether the dark energy evolutionary information inferred from such multi-dataset combinations is fully robust. With the rapid advancement of next-generation spectroscopic surveys and improved data combination techniques, future observations will provide the statistical power necessary to definitively test the dynamical evolution of dark energy.

\begin{acknowledgments}
This work has been supported by the National Natural Science Fund of China under grant Nos. 12675062 and 12547101; and the Fundamental Research Funds for the Central Universities grant No. 2026CDJZKPT-10.
\end{acknowledgments}

\bibliography{refs}

\end{document}